\ifdefined\DuoAnonymous
\documentclass[sigconf,review]{acmart}
\setcopyright{none}
\acmConference[MICRO 2026]{59th IEEE/ACM International Symposium on Microarchitecture}{October 31--November 04, 2026}{Athens, Greece}
\acmYear{2026}
\acmISBN{}
\acmDOI{}
\else
\documentclass[sigconf,nonacm]{acmart}
\fi

\usepackage{algorithm,algorithmic}
\usepackage{balance}

\providecommand{\doi}[1]{\href{https://doi.org/#1}{\nolinkurl{#1}}}
\newtheorem{duotheorem}{Theorem}

\newcommand{\Fcz}{F_{\mathrm{CZ}}}
\newcommand{\Ftot}{F_{\mathrm{total}}}
\newcommand{\Ltot}{L_{\mathrm{total}}}
\newcommand{\us}{\,\mu\mathrm{s}}
\newcommand{\um}{\,\mu\mathrm{m}}
\newcommand{\AOD}{\mathrm{AOD}}
\newcommand{\SLM}{\mathrm{SLM}}
\newcommand{\microsubmissionnumber}{NaN}

\newcommand{\FastTime}{1.92}

\newcommand{\TwoScore}{99.077\%}

\newcommand{\TraceSpeed}{50.9}
\newcommand{\FastSpeed}{37.9}
\newcommand{\FastWins}{20}
\newcommand{\FastLosses}{9}
\newcommand{\FastDelta}{+6.58}
\newcommand{\QualityWins}{26}

\newcommand{\QualityDelta}{+8.86}

\newcommand{\LeaveGraphs}{+2.86}

\newcommand{\NeatQualDelta}{+7.92}

\newcommand{\TallQualDelta}{+40.39}
\newcommand{\ZacDelta}{+15.85}

\newcommand{\ZacPairs}{21}

\newcommand{\DasCount}{21}

\newcommand{\OlsCount}{22}

\newcommand{\DasCutoffs}{8}

\newcommand{\StatFrames}{351.0}
\newcommand{\StatGain}{0.001759}
\newcommand{\StatBreak}{6.01\times 10^{-6}}

\newcommand{\QftStaticSurvival}{3.13\times 10^{-15}}
\newcommand{\QftDynamicSurvival}{3.06\times 10^{-12}}
\newcommand{\TransCut}{72.1\%}
\newcommand{\CohCut}{33.2\%}
\newcommand{\OverheadCut}{31.4\%}

\newcommand{\GraphsRatio}{1.07}

\newcommand{\QftRatio}{977}
\newcommand{\SweptPass}{18}

\newcommand{\SweptTotal}{203}

\newcommand{\SweptLoaded}{15{,}820}
\newcommand{\SweptEmpty}{12{,}981}

\newcommand{\NeatSweep}{1}
\newcommand{\MqtSweep}{7}
\newcommand{\Waves}{42{,}795}
\newcommand{\WaveMedian}{62.61}
\newcommand{\WaveMax}{153.67}
\newcommand{\Windows}{1{,}032}
\newcommand{\WinMedian}{118.61}
\newcommand{\WinMin}{56.97}
\newcommand{\WinMax}{3{,}601.14}
\newcommand{\WinHidden}{646}
\newcommand{\ExSingle}{471.33}
\newcommand{\ExSerial}{174.65}

\newcommand{\ExAod}{110.65}
\newcommand{\SlowIdent}{29}

\newcommand{\ConcThreshold}{30}
\newcommand{\SeqThreshold}{20}

\newcommand{\RandomStaticWaves}{388}
\newcommand{\RandomDualWaves}{274}

\newcommand{\QftStaticWaves}{1{,}442}
\newcommand{\QftDualWaves}{288}

\newcommand{\NestedCount}{87}
\newcommand{\NestedTotal}{87}

\newcommand{\MinStaticMs}{220}
\newcommand{\MaxStaticExactMs}{1{,}137}

\newcommand{\ValidMqt}{43}
\newcommand{\QftFrames}{136{,}550}

\newcommand{\QftGiB}{133.3}

\newcommand{\QecCount}{10}
\newcommand{\QecWins}{10}

\newcommand{\RepUniFastMs}{1.39}
\newcommand{\RepUniFastIqr}{0.002}
\newcommand{\RepUniNeatMs}{60.80}

\newcommand{\KinMinBp}{+11.85}
\newcommand{\KinMaxBp}{+21.06}

\newcommand{\SweptAllTotal}{691}
\newcommand{\SweptNatAllPass}{232}

\newcommand{\SweptMaxSerShare}{93.5\%}

\newcommand{\SweptScaleOvlpShare}{43.5\%}

\newcommand{\NeatTenQualBp}{+7.87}

\newcommand{\NeatTenQualRetainPct}{99.3\%}
\newcommand{\NeatTenQualWins}{26}

\newcommand{\TwNeatStatic}{98.864\%}
\newcommand{\TwNeatSerial}{99.044\%}
\newcommand{\TwNeatConc}{99.057\%}
\newcommand{\TwNeatSerBp}{17.99}
\newcommand{\TwNeatOvlpBp}{1.27}

\newcommand{\TwNeatRegFrames}{160.7}
\newcommand{\TwNeatActFrames}{15.5}

\newcommand{\TwRegCeil}{1.33\times 10^{-6}}
\newcommand{\TwNeatRegStar}{7.59\times 10^{-7}}
\newcommand{\TwNatRegStar}{9.74\times 10^{-7}}
\newcommand{\TwNeatActStar}{7.99\times 10^{-6}}
\newcommand{\TwNatActStar}{1.07\times 10^{-5}}

\newcommand{\TwFamReoptGraphs}{1.10\times 10^{-5}}

\newcommand{\TwFamReoptAdder}{5.87\times 10^{-5}}
\newcommand{\JitNeatWins}{659}

\newcommand{\JitNeatTwoPct}{97.1\%}

\newcommand{\ScaleRandomDynOwnBp}{+1.4}
\newcommand{\ScaleQftDynOwnBp}{+71.9}

\newcommand{\ScaleGraphsMeanMovers}{611}

\newcommand{\ScaleQftMeanSlmMovers}{5.31}
\newcommand{\StreamVecMiB}{2.22}
\newcommand{\StreamVecZlibKiB}{260}

\newcommand{\SpecMinQubits}{32}
\newcommand{\SpecMaxQubits}{1{,}000}

\newcommand{\SpecFixLowOvlpBp}{+0.15}

\newcommand{\SpecFixHighOvlpBp}{+5.29}

\newcommand{\SpecReoptLowOvlpBp}{+0.76}

\newcommand{\SpecReoptHighOvlpBp}{+25.2}

\newcommand{\ConfQubits}{192}
\newcommand{\ConfMeanShiftUm}{64}

\newcommand{\ConfPeakOvlpBp}{+1.05}
\newcommand{\LbUniTotStages}{1{,}884}
\newcommand{\LbUniSuffStages}{1{,}218}
\newcommand{\LbUniActiveStages}{666}
\newcommand{\LbUniOpenStages}{659}
\newcommand{\LbUniPureCert}{7}

\newcommand{\CleanQftSixtyFourTotBp}{+18.0}

\newcommand{\CleanQftTwoFiveSixTotBp}{+47.4}
\newcommand{\CleanAqftEightTotBp}{+169.5}

\newcommand{\CleanAqftSixteenTotBp}{+163.1}
\newcommand{\CleanAqftTwentyFourTotBp}{+367.1}

\newcommand{\CleanAqftThirtyTwoTotBp}{+262.8}

\newcommand{\ContNeatZeroPct}{97.7\%}
\newcommand{\ContNeatTwoPct}{97.0\%}
\newcommand{\ContNeatTwoBp}{+0.81}

\newcommand{\CleanAqftThirtyTwoShare}{9.9\%}
\newcommand{\AqftUnitInfid}{8.88\times 10^{-16}}

\newcommand{\PredATotRuns}{76}

\newcommand{\PredBTotRuns}{64}

\newcommand{\PredBWorkloads}{16}

\newcommand{\PredBConfSec}{294.3}

\newcommand{\PredBConfMeanBp}{0.34}

\newcommand{\FrontBTightWithin}{55}
\newcommand{\FrontBTightSeconds}{315.7}

\newcommand{\PredCalRuns}{348}

\newcommand{\FrontCalibrationCount}{348}

\newcommand{\ParentAdderBp}{+5.79}

\newcommand{\ParentSmallBp}{-1.33}

\newcommand{\ParentLargeBp}{+0.94}

\newcommand{\CertSkewPass}{7}

\newcommand{\PairBLocalMean}{2.28}

\newcommand{\PairBShuffleLow}{1.01}
\newcommand{\PairBShuffleMed}{1.27}
\newcommand{\PairBShuffleHigh}{6.74}

\newcommand{\ChannelTwoTotalBp}{102.51}
\newcommand{\ChannelTwoTotalNats}{665.1}
\newcommand{\ChannelTwoSerialBp}{90.72}

\newcommand{\ChannelTwoOvlpBp}{11.79}

\newcommand{\ChannelTwoNativeBp}{235.43}

\newcommand{\ChannelFiveTotalNats}{370.0}
\newcommand{\ChannelFiveSerialBp}{42.97}

\newcommand{\ChannelFiveOvlpBp}{13.92}

\newcommand{\ChannelFiveNativeBp}{189.82}

\newcommand{\ChannelLayerTotalBp}{93.51}

\newcommand{\ChannelNoiseOvlpBp}{7.03}

\newcommand{\ChannelSlowFrames}{0}

\newcommand{\PhysDraws}{1{,}000}
\newcommand{\PhysDepth}{418}
\newcommand{\PhysDepthSpread}{16}
\newcommand{\PhysTemp}{7}
\newcommand{\PhysFreq}{85.7}
\newcommand{\PhysWaist}{0.525}
\newcommand{\PhysExponent}{3.06}

\newcommand{\CoupledDynMedian}{2.58}
\newcommand{\CoupledDynLow}{0.03}
\newcommand{\CoupledDynHigh}{14.03}
\newcommand{\CoupledOverlapMedian}{0.02}
\newcommand{\CoupledNewCert}{4}
\newcommand{\CoupledSigmaScenario}{0.68}
\newcommand{\CoupledDynThreshold}{0.5}
\newcommand{\CoupledOvlpThreshold}{0.1}
\newcommand{\CoupledDynCeiling}{1.08}
\newcommand{\CoupledAqftDynMedian}{194.75}
\newcommand{\CoupledAqftOvlpMedian}{6.50}
\newcommand{\UserRunDeadlines}{2,\allowbreak 4,\allowbreak 8,\allowbreak 16,\allowbreak 32,\allowbreak 64}

\newcommand{\UserGatedMax}{3.60}

\newcommand{\UserGatedTime}{294.3}

\newcommand{\UserAnytimeMean}{0.17}
\newcommand{\UserAnytimeTime}{702.2}
\newcommand{\UserMaxDeadline}{64}
\newcommand{\UserLeadDeadline}{8}

\begin{document}

\ifdefined\DuoAnonymous
\title[Duo: Dual-Carrier Transport in Zoned Neutral-Atom Processors]{Duo: Compiling for Dual-Carrier Transport in Zoned\texorpdfstring{\\}{ }Neutral-Atom Processors}
\author{\normalsize{MICRO 2026 Submission \textbf{\#\microsubmissionnumber} -- Confidential Draft -- Do NOT Distribute!!}}
\renewcommand{\shortauthors}{}
\else
\title[Joint Compilation of AOD and Dynamic-SLM Transport in Neutral-Atom Arrays]{Joint Compilation of AOD and Dynamic-SLM\texorpdfstring{\\}{ }Transport in Neutral-Atom Arrays}
\protected\def\duoc{,}
\protected\def\duosep{,\quad}
\newcommand{\duosup}[1]{\texorpdfstring{\textsuperscript{#1}}{}}
\newcommand{\duoast}{\raisebox{-0.28ex}{*}}
\author{Xi Zhao\duosup{1}\texorpdfstring{\duosep}{; }Zhenming Zhang\duosup{2\duoc 3}\texorpdfstring{\duosep}{; }Jingbo Wang\duosup{1\duoc\duoast}\texorpdfstring{\duosep}{; }Dong E. Liu\duosup{1\duoc 4\duoc 5\duoc\duoast}}
\affiliation[obeypunctuation=true]{%
  \normalsize
  \textsuperscript{1}\institution{Beijing Academy of Quantum Information Sciences}, \city{Beijing} 100193, \country{China}\\
  \textsuperscript{2}Laboratory of Quantum Information, University of Science and Technology of China, Hefei 230026, China\\
  \textsuperscript{3}Hefei National Laboratory, University of Science and Technology of China, Hefei 230088, China\\
  \textsuperscript{4}State Key Laboratory of Low Dimensional Quantum Physics, Department of Physics, Tsinghua University, Beijing 100084, China\\
  \textsuperscript{5}Frontier Science Center for Quantum Information, Beijing 100184, China\\[2pt]
  \href{mailto:wangjb@baqis.ac.cn}{\nolinkurl{wangjb@baqis.ac.cn}},\quad
  \href{mailto:dongeliu@mail.tsinghua.edu.cn}{\nolinkurl{dongeliu@mail.tsinghua.edu.cn}}%
}
\thanks{\textsuperscript{\duoast}Corresponding authors.}

\renewcommand{\shortauthors}{Xi Zhao, Zhenming Zhang, Jingbo Wang, and Dong E. Liu}
\fi

\begin{abstract}
A crossed acousto-optic deflector (AOD) must preserve row and column order as it moves neutral atoms. A dynamic spatial light modulator (SLM) can move blocked atoms independently, but refreshing it affects the entire register. Duo decides when to offload moves to the SLM and when to run both carriers concurrently.

Duo first optimizes the AOD route. On 29 circuits with native arrays, Duo-Static's fast solver runs $\FastSpeed\times$ faster than NEAT and improves effective fidelity per CZ (\FastDelta{}\,basis points, bp). Duo skips SLM routing when a lower bound rules out improvement. At $700\us$ per frame, all 29 circuits retain their static routes. At a projected $2\us$, Duo gains $17.42$\,bp over Static Quality. Serial offload accounts for $16.44$\,bp and overlap adds $0.97$\,bp. In \CertSkewPass{} stages, concurrent transport beats every serial schedule with the same endpoints under the fixed-loss model, even with $\pm2\us$ launch skew. The value of overlap grows on narrow stages in large registers. For a 1,000-qubit approximate quantum Fourier transform on orthogonal channels, overlap contributes \ChannelTwoOvlpBp{} of \ChannelTwoTotalBp{}\,bp when each turn takes $1\us$ and costs half a handoff. The projected gains depend on how heating accumulates across frames.

Using one static compilation per configuration, Duo selects a mode across \PredBTotRuns{} held-out runs with \PredBConfMeanBp{}\,bp regret relative to the best of the three modes, compared with \PairBLocalMean{}\,bp for equal-time per-configuration search.
\end{abstract}


\maketitle
\ifdefined\DuoAnonymous\else
\hypersetup{pdfauthor={Xi Zhao, Zhenming Zhang, Jingbo Wang, and Dong E. Liu}}
\fi
\raggedbottom

\section{Introduction}\label{sec:intro}

When should a neutral-atom processor use a second optical carrier? Consider two 1,000-qubit benchmarks. On a graph circuit, our compiler, \textbf{Duo}, moves an average of \ScaleGraphsMeanMovers{} atoms per stage using only the acousto-optic deflector (AOD). In a variant of the quantum Fourier transform (QFT), the average falls to just 10.4 atoms per stage. For this circuit, enabling a second carrier at a projected $2\us$ per frame cuts the AOD wave count from 11,600 to 3,534.

\begin{figure*}[!t]
\centering\includegraphics[width=\textwidth]{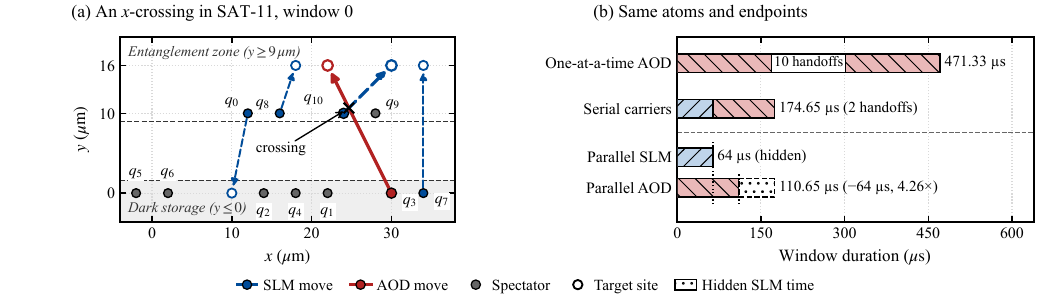}
\caption{Five moves in \texttt{sat\_n11} at a projected $2\us$ per frame. (a) The SLM carries $q_{10}$ and the AOD carries $q_3$. Filled and hollow circles mark starts and targets, respectively. (b) Moving one atom at a time on the AOD takes \ExSingle{}\,$\mu$s. Offloading four moves to the SLM reduces the time to \ExSerial{}\,$\mu$s in sequence and \ExAod{}\,$\mu$s in parallel.}
\Description{Spatial trajectories of five atom moves with an x-crossing alongside timing diagrams for sequential AOD, serial dual-carrier, and concurrent dual-carrier execution.}
\label{fig:motivate}
\end{figure*}

A single move can force the entire register to wait. Zoned processors bring atoms within Rydberg blockade range for two-qubit gates~\cite{coherenttransport,bluvstein2024,faulttolerant2026}. A crossed AOD moves a grid of traps in one wave while preserving row and column order~\cite{neat,zac,mqt}. In Figure~\ref{fig:motivate}a, $q_{10}$ starts to the left of $q_3$ and must finish to its right. No single AOD wave can complete both moves. Every qubit loses coherence during the extra wave.

ZAC and PowerMove can use multiple AODs~\cite{zac,powermove}. With just one AOD, Duo turns the traps that normally hold atoms still into a second carrier. A dynamic spatial light modulator (SLM) can steer these traps independently~\cite{engel,hoare,slmassembly}. In Figure~\ref{fig:motivate}b, offloading four moves to the SLM cuts trap handoffs from ten to two even if the carriers run in sequence. Overlap hides all $64\us$ of SLM motion. Each refresh still incurs loss across the entire register.

A short move can be too expensive to justify a refresh on its own, yet worth adding to a frame that another atom already needs. Duo therefore chooses groups of moves to offload. We let the compiler reroute as we add each hardware capability, separating the value of a second carrier from that of a shared clock.
\begin{enumerate}
\item \textbf{One AOD.} Duo-Static reuses gate sites and jointly chooses waypoints for blocked atoms. With NEAT's trap layout~\cite{neat} and at most ten tones per axis, Duo-Static Quality achieves higher modeled fidelity per CZ than NEAT on \NeatTenQualWins{} of 29 circuits.
\item \textbf{A second carrier.} We derive a lower bound on offload loss. Duo skips SLM routing if the bound already exceeds the cost of its AOD route. It accepts a new route only if verified loss decreases. Duo checks occupied and empty AOD traps throughout motion and meets the clearance target in all \SweptAllTotal{} tests.
\item \textbf{A shared clock.} At $2\us$ per frame, reoptimized serial routes capture 94.4\% of Duo's gain in modeled fidelity per CZ over static routing on 29 circuits. Can a better serial compiler always match concurrent transport? A separate lower bound on serial loss gives \CertSkewPass{} counterexamples. In these stages, \emph{no serial schedule} with the same endpoints matches Duo's concurrent route under the fixed-loss model.
\end{enumerate}

\section{Architecture, Transit Models, and Cost Ledger}\label{sec:model}

\begin{figure*}[!t]
\centering\includegraphics[width=\textwidth]{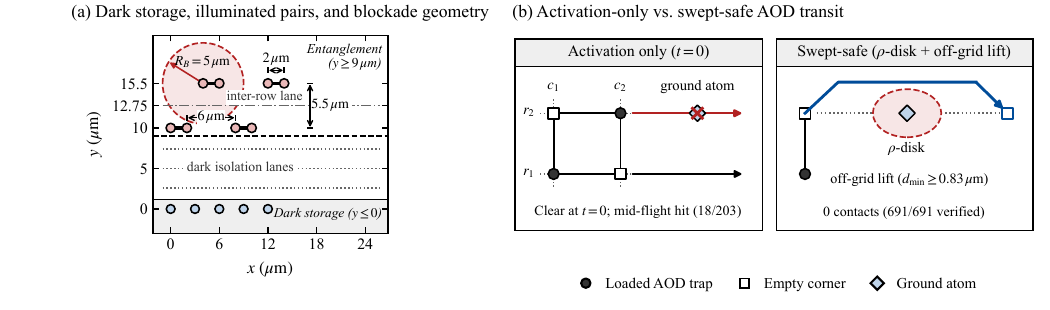}
\caption{Zoned geometry and AOD transit contracts. (a) Gate rows ($y\ge 10\um$, lit for $y\ge 9\um$) pair partners $2\um$ apart inside $R_B=5\um$, spacing adjacent pairs ($6\um$) and rows ($5.5\um$) beyond $R_B$; dark lanes ($2.6, 5.0, 7.4, 12.75\um$) clear gate traps by $\ge 2.6\um > 1.73\um$. (b) Activation checks pickup ($t{=}0$), whereas swept-safe routing clears $\rho$-disks around ground atoms mid-flight.}
\Description{Zoned storage and entanglement geometry alongside schematics contrasting activation-only pickup checks against continuous swept-safe AOD clearance.}
\label{fig:contract}
\end{figure*}

\subsection{Zoned optical layout and carrier kinematics}
Figure~\ref{fig:contract}a shows the focal plane: dark storage occupies $y\le 0$ and Rydberg beams illuminate $y\ge 9\um$ (gate rows from $y=10\um$). During a global CZ pulse, intended partners sit $2\um \le R_B=5\um$ apart while all other lit pairs exceed $R_B$; unpaired lit atoms pay spectator idle loss. Duo targets either synthesized native layouts or externally supplied trap coordinates and masks.

A crossed 2D AOD drives $R$ row and $C$ column tones, forming an $R{\times}C$ Cartesian grid of loaded traps and empty corners. Within one wave, active tones translate affinely without merging, splitting, or crossing, taking~\cite{coherenttransport,neat}
\begin{equation}
 t_{\AOD}(D)=200\us\sqrt{D/(110\um)}
 \label{eq:aod}
\end{equation}
for longest Euclidean trip $D$, plus $15\us$ per pickup or drop round. On a dynamic SLM, each $\tau$-frame steps moving traps up to $\delta=0.5\um$; distance $d_q>0$ takes $k_q=\lceil d_q/\delta\rceil$ frames ($k_{\rm ver}(d_q)=\max(1,\lceil(d_q-10^{-9})/\delta\rceil)$ at $10^{-9}\um$ tolerance) inside a $K=\max_q k_q$-frame substep ($K\tau$). Disjoint SLM and AOD movers in window $w$ sum durations serially or share a clock of duration
\begin{equation}
 t_w=\max\{t_{\AOD}(w),t_{\SLM}(w)\}.
 \label{eq:clock}
\end{equation}
Across \SweptTotal{} native portfolio runs, \Waves{} AOD waves have median duration \WaveMedian{}\,µs (max \WaveMax{}\,µs); across \Windows{} concurrent windows, AOD streams span \WinMin{}--\WinMax{}\,µs (median \WinMedian{}\,µs), hiding all SLM motion in \WinHidden{} windows.

\subsection{Transit geometry: activation vs.\ swept-safe}
Prior zoned evaluations~\cite{neat,zac,mqt} check AOD grid legality at pickup (\emph{activation contract}), relying on axial focus offset over ground atoms; only \SweptPass{}/\SweptTotal{} native Duo traces (\NeatSweep{}/29 NEAT, \MqtSweep{}/29 MQT Matching) avoid in-plane crossings (\SweptLoaded{} loaded, \SweptEmpty{} empty-corner passes). For co-planar beams, Duo's \emph{swept-safe contract} (Figure~\ref{fig:contract}b) forbids any loaded or empty corner within $\rho\in\{10^{-5}, 0.25, 0.50, 0.75\}\um$ of a ground atom during motion. In both contracts, piecewise-affine relative SLM segments $r+uv$ ($u\in[0,1]$) maintain
\begin{equation}
 \min_{0\leq u\leq1}\|r+uv\|\ \geq\ d_{\rm clr}=1.73\um
 \label{eq:clear}
\end{equation}
(to $10^{-6}\um$) against stationary atoms, SLM movers, and active AOD corners. Section~\ref{sec:eval_dual} further verifies compiled windows in continuous time over $0.25\us$ monotone sub-intervals (constant staircase SLM positions vs.\ straight S-curve AOD segments) across launch skew $|\Delta t_0|$.

\begin{table}[!tbp]
\caption{Physical model parameters. Shared single-AOD constants follow~\cite{neat,zac}; dynamic SLM parameters span co-design sweeps ($\tau\in[1,700]\us$).}
\label{tab:physics}
\footnotesize\centering
\setlength{\tabcolsep}{1.5pt}
\begin{tabular*}{\linewidth}{@{\extracolsep{\fill}}ll@{}}
\toprule
Quantity & Canonical value\\\midrule
\multicolumn{2}{@{}l}{\itshape Shared single-AOD and gate model}\\
CZ / 1Q gate survival & $0.995$ / $0.9997$\\
CZ / 1Q gate duration & $0.27\us$ / $52\us$\\
Trap handoff survival / duration & $0.999$ / $15\us$\\
Illuminated spectator survival / $T_2$ & $0.9975$ / $1.5\,\mathrm{s}$\\
Min.\ tone spacing $d_s$ / blockade $R_B$ & $2\um$ / $5\um$\\\midrule
\multicolumn{2}{@{}l}{\itshape Dynamic SLM model and co-design sweeps}\\
SLM clearance $d_{\rm clr}$ / step $\delta$ & $1.73\um$ / $0.5\um$\\
Frame time $\tau$ (12-point sweep) & $700, 50, 10, 2\us$ ($1$--$700\us$)\\
Moving log loss $\epsilon_{\rm mov}$ & $-\ln(0.99998)\approx 2.00\times 10^{-5}$\\
Stationary log loss $\epsilon_{\rm stat}$ & $-\ln(0.999999)\approx 1.00\times 10^{-6}$\\
Swept-safe AOD clearance $\rho$ & $\{10^{-5}, 0.25, 0.50, 0.75\}\um$\\
\bottomrule
\end{tabular*}
\end{table}

\subsection{Unified physical loss ledger}
One experiment reports rearrangement survival at a $696\us$ SLM refresh time and $284\us$ synthesis time~\cite{hoare}. A separate device switches at $>10\,\mathrm{MHz}$~\cite{ripa}. These results leave the joint speed and loss of a dual-carrier device open. We therefore sweep $\tau$ from $1$ to $700\us$ (Table~\ref{tab:physics}) and vary losses independently in Section~\ref{sec:eval_dual}. We treat $2\us$ as a projection. With $c_x=-\ln f_x$, circuit log loss is
\begin{align}
 \Ltot &= N_{\rm CZ} c_{\rm CZ}+N_1 c_1+N_{\rm tr}c_{\rm tr}
     +N_{\rm idle}c_{\rm idle} +nT/T_2+L_{\SLM},
 \label{eq:loss}\\
 L_{\SLM} &= \sum_j\big[M_j\epsilon_{\rm mov}
              +(nK_j-M_j)\epsilon_{\rm stat}\big],
 \label{eq:frames}
\end{align}
where $N_{\rm tr}$ counts pickups/drops, $T$ is duration, and $M_j=\sum_q k_q$ counts moving atom-frames in a $K_j$-frame substep. The last four terms of Eq.~\eqref{eq:loss} form \emph{controllable overhead}. We report $\Ftot=e^{-\Ltot}$ ($-\log_{10}\Ftot=\Ltot/\ln 10$) and $\Fcz = e^{-\Ltot/N_{\rm CZ}}$ ($1\,\mathrm{bp}=10^{-4}$ in $\Fcz$); commits require strictly lower verified $\Ltot$.

\paragraph{Atom-informed sensitivity model.}
A separate coupled model uses Engel's \PhysDepth{}(\PhysDepthSpread{})\,µK depth, \PhysTemp{}\,µK initial temperature, \PhysFreq{}\,kHz radial frequency and \PhysWaist{}\,µm waist~\cite{engel}. It fits the measured transport thresholds and compares per-step heating with accumulated $N^{\PhysExponent}$ heating. A common temporal intensity perturbation acts on every atom; movers additionally pay displacement-dependent saddle and harmonic-heating losses. Optical tails set a differential light-shift scenario with an explicit isolation prior. Wei's spatial uniformity and on-state settling residual~\cite{ripa} do not measure temporal noise. The \PhysDraws{}-draw bands combine reported variation with declared priors, not experimental confidence intervals. MHz atom transport remains an extrapolation. The original certificates use Eq.~\eqref{eq:frames}; the coupled-model lower bound drops nonnegative moving/history losses rather than substituting a fitted per-frame rate.

\section{Compiler Architecture and Algorithms}\label{sec:design}

\begin{figure*}[!t]
\centering\includegraphics[width=\textwidth]{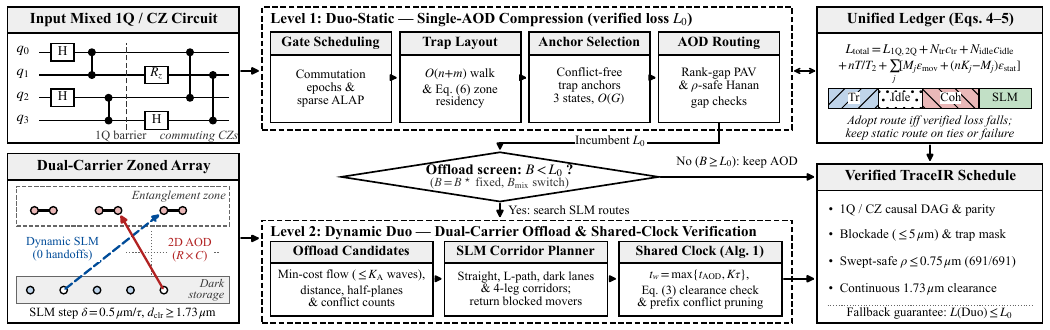}
\caption{Duo uses the verified AOD route as a fallback. When the lower bound on offload loss is below $L_0$, Duo searches for SLM routes and checks both carriers on a shared clock. It adopts a new route only if the verified loss decreases.}
\Description{System overview connecting mixed quantum circuits and zoned dual-carrier optics through Level-1 Duo-Static, the offload lower-bound screen, and Level-2 dual-carrier routing.}
\label{fig:overview}
\end{figure*}

Duo first tries to resolve movement conflicts with one AOD (Figure~\ref{fig:overview}). Duo-Static schedules gates, reuses traps and routes the remaining moves to obtain a verified stage loss $L_0$ (Sections~\ref{sec:sched}--\ref{sec:swept}). Dynamic Duo then checks whether saving handoffs or hiding transport time could offset the SLM refresh cost. Only stages that pass this test enter the search for serial or concurrent routes (Section~\ref{sec:dual}). Duo scores each route with Eq.~\eqref{eq:loss}.

\subsection{Commutation-aware gate scheduling}\label{sec:sched}
Pure-CZ circuits admit degree-prioritized edge coloring across all gates; on mixed 1Q/CZ circuits, local 1Q gates form wire barriers separating commuting CZ epochs. Duo evaluates up to three causal schedulers: \textsc{WavefrontCommute} (maximum disjoint CZ matchings per epoch), \textsc{WavefrontStrict} (strict DAG wavefronts), and \textsc{WavefrontALAP} (reverse-DAG critical sinks, active in Fast when occupancy $\le 1/8$ and inherited by Balanced/Quality). Critical depth, trap reuse, and ready degree break ties; parallel 1Q gates batch between stages.

\subsection{Array synthesis and two-layer placement}\label{sec:layout}
Native synthesis sizes the gate zone for the widest CZ matching using $2\um$ pairs, $5.5\um$ row pitch, and $8/12/10\um$ staggers (two-/three-class or $4\um$ vertical SLM lanes), adding pair slack on dense graphs, aligning storage/gate columns, and refining small/medium registers via 2D swaps. Because the union of the first two CZ matchings has degree $\le 2$ (paths and even cycles), an $O(n{+}m)$ alternating walk places path neighbors in adjacent columns without cuts and pays $\le 1$ non-local edge per cycle. On frozen arrays, Duo ingests exact traps, tone caps, and zone masks, splitting stages exceeding pair capacity.

\begin{figure*}[!t]
\centering\includegraphics[width=\textwidth]{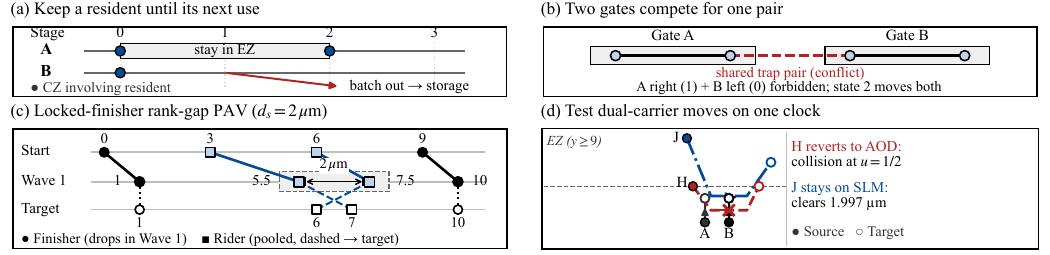}
\caption{Stage primitives: (a) cost-gated residency keeps $A$ in the gate zone and batches $B$'s exit; (b) shared pairs forbid inward $(1,0)$ anchors; (c) four-tone PAV ($d_s{=}2\um$) from $(0,3,6,9)$ to $(1,7,6,10)$ locks $\{1,4\}$ and pools $(5,2){\to}(3.5,3.5)$ into $(1,5.5,7.5,10)$; (d) concurrent corridors $H,J$ vs.\ AOD sweep $B$ ($H$ reverts at $u{=}1/2$, $J$ clears $1.997\um$).}
\Description{Schematics of zone residency, shared-pair anchor exclusion, four-tone isotonic PAV projection, and concurrent corridor clearance.}
\label{fig:worked}
\end{figure*}

\subsection{Cost-gated zone residency}
Returning an atom to dark storage after a CZ pulse and reloading it $g$ stages later costs four handoffs plus two wave shares ($w=n(115\us)/T_2$, scaled by $\alpha$), whereas keeping it in the gate zone pays $g\,c_{\rm idle}$. Duo retains a resident atom whenever
\begin{equation}
 g\leq\max\!\left(1,\left\lfloor(4c_{\rm tr}+\alpha w)/c_{\rm idle}\right\rfloor\right),
 \label{eq:resident}
\end{equation}
capping the threshold by a short SLM step into the nearest dark lane when $\tau\le 50\us$. Departing residents batch into shared evacuation waves once idle savings exceed a wave share or gate-zone occupancy nears capacity (Figure~\ref{fig:worked}a).

\subsection{Choosing which atoms stay in place}
Keeping one CZ partner in its gate trap saves a pickup and a drop. Two gates can compete for the same pair of traps if both keep an atom in place and pull the other partner inward (Figure~\ref{fig:worked}b). The stage matching and the pairs already occupied form paths and even cycles. Orienting each component puts the right operand of gate $i$ next to the left operand of gate $i+1$.

Duo assigns each gate one of three states, anchoring the left operand ($0$), anchoring the right ($1$), or moving both ($2$). Only the adjacent choice $(1,0)$ double-books a pair. With additive cost $c_i(s)$ and infinite cost for unavailable anchors, a path starts with $D_1(s)=c_1(s)$ and uses
\[
 D_i(s)=c_i(s)+\min_{r:\,(r,s)\neq(1,0)} D_{i-1}(r).
\]
For cycles, Duo tries each initial state and checks the closing edge. The three-state dynamic program minimizes the anchor cost in $O(G)$ time for $G$ gates.

Surrogate costs price displacement, next-stage reuse, mate eviction, and ($\tau>0$) SLM frame surrogates. Fresh pairs use exact min-cost assignment on moderate stages and rank-guided greedy matching on wide stages, retaining whichever stage trace scores lower under Eq.~\eqref{eq:loss}.

\subsection{Moving blocked atoms across waves}\label{sec:pav}
When two targets reverse tone order, releasing and reloading a blocked atom adds two handoffs. Duo keeps atoms airborne across waves in a buffer of 24--44 atoms, subject to tone limits. As in NEAT~\cite{neat}, an unfinished atom can make progress in the current wave. The challenge is that moving it closer to its target can leave too little room for its neighbors.

Duo first selects the atoms that will reach their targets in this wave (\emph{finishers}). It places the other atoms (\emph{riders}) jointly on each axis. Let $y_i$ be the target of tone $i$ in the current order. If tones $a<b$ finish together, their targets must satisfy $y_b-y_a\ge (b-a)d_s$. Summing the intervening gaps gives this condition. Conversely, placing the intervening tones $d_s$ apart starting at $y_a$ shows that the condition suffices.

For waypoints $x_i$, set $z_i=x_i-id_s$ and $u_i=y_i-id_s$. The spacing constraints become $z_i\le z_{i+1}$. Between consecutive finishers Duo solves
\[
 \min_{u_a\le z_{a+1}\le\cdots\le z_{b-1}\le u_b}\ \sum_{a<i<b} w_i(z_i-u_i)^2.
\]
Pool-Adjacent-Violators (PAV)~\cite{barlow1972} merges adjacent blocks whose means violate the order, using their weighted mean. Clipping the fitted means to $[u_a,u_b]$ preserves order and minimizes the bounded objective. Outside the outermost finishers only one bound applies. Each merge removes a block, so fitting $m$ tones takes $O(m)$ time. Adding back $id_s$ restores the required gaps. During synchronous motion each gap interpolates between two legal gaps.

\paragraph{Example and finisher selection.}
In Figure~\ref{fig:worked}c, tones $1$ and $4$ can finish together because $10-1\ge 3d_s$ for $d_s=2\um$. Shifting the targets gives $(1,5,2,4)$. PAV replaces $5$ and $2$ by their mean, $3.5$. Restoring the gaps yields waypoints $(1,5.5,7.5,10)\um$. On one axis, a longest nondecreasing subsequence of the shifted targets selects a largest feasible set of finishers in $O(m\log m)$ time. With two axes the decision problem is NP-complete~\cite{vanbevern2014}. Duo uses exact or greedy clique search on the bounded buffer, with micro-shifts and a fallback route.

\subsection{Checking clearance during motion}\label{sec:swept}
Slowing an AOD wave leaves its spatial footprint unchanged. Even an empty grid corner can sweep over a stationary atom (Figure~\ref{fig:contract}b). For $\rho>0$, Duo checks every active corner along each segment before committing a wave. A failed attempt leaves the trap state unchanged. For the relative segment in Eq.~\eqref{eq:clear}, the closest point occurs at $u^\star=\min\{1,\max\{0,-r^\top v/\|v\|^2\}\}$ for $v\neq 0$. When $v=0$, the distance is constant. Evaluating the distance at this point catches a crossing between two legal endpoints.

For a single atom, Duo searches a Hanan grid through the endpoints, open lanes and obstacle boundaries. Duo bounds each obstacle by an open square with half-width at least $\rho$. A path through a free cell can follow its boundary instead because the grid includes all square edges. The resulting grid path clears the disks, though a diagonal passage between disks may be lost. For a group, Duo first shifts the entire wave into a lane between rows, preserving tone order and spacing. If a column blocks the shift, Duo can route it separately. Each candidate still undergoes the full clearance check.

\subsection{When to use the SLM}\label{sec:dual}
Moving an atom exclusively on the SLM saves two handoffs worth $a=-2\ln f_{\rm tr}$ but every frame affects all $n$ atoms. At fixed duration, the extra cost of moving one atom for $k$ frames is $k\Delta_\epsilon$, where $\Delta_\epsilon=\epsilon_{\rm mov}-\epsilon_{\rm stat}\ge 0$. Comparing this term alone with $a$ suggests a cutoff of $\delta\lfloor a/\Delta_\epsilon\rfloor=52.5\um$ at the canonical settings. That cutoff ignores both register-wide loss and time saved by overlap. On ten qubits at $2\us$ per frame, hiding a $53\um$ SLM trip ($212\us$) inside a $110\um$ AOD wave ($230\us$) reduces loss from $0.00666$ to $0.00661$.

\paragraph{Screening before pathfinding.}
Duo compares a lower bound $B$ on offload loss with the verified AOD cost $L_0=L_{\rm tr,\AOD}+\lambda T_{\AOD}$, where $\lambda=n/T_2$. If $B\ge L_0$, no offload in the search space can improve the stage. If $B<L_0$, the outcome remains open. Duo still has to route the moves, check clearance and compute the resulting loss.

First suppose each of the $M$ movers uses one carrier throughout the stage. For a nonempty subset $S$ assigned to the SLM, let $d_i$ denote displacement, $k_i=\lceil d_i/\delta\rceil$ the minimum ideal frame count, $K=\max_{i\in S} k_i$, and $D$ the longest remaining AOD displacement (zero if none). With $A(D)=2t_{\rm tr}+t_{\AOD}(D)$ for $D>0$ and $A(0)=0$, any such route incurs at least
\begin{equation}
 B(S)=a(M-|S|)+\Delta_\epsilon\textstyle\sum_{i\in S}k_i+n\epsilon_{\rm stat}K+\lambda\max\{\tau K,A(D)\}.
 \label{eq:cert}
\end{equation}
The first three terms charge the unavoidable handoffs, moving atom-frames and register refreshes. The longest AOD trip can span multiple waves. If its legs have lengths $\ell_j$, the triangle inequality and Eq.~\eqref{eq:aod} give
\[
 \sum_j t_{\AOD}(\ell_j)\ge t_{\AOD}\!\left(\sum_j \ell_j\right)\ge t_{\AOD}(D).
\]
Partitioning a trip therefore cannot evade the flight-time charge. Taking the larger carrier duration lets the shorter one overlap completely. The bound remains valid if conflicts force extra handoffs or detours.

Sorting distances gives $B^\star=\min_{S\neq\emptyset} B(S)$ in $O(M\log M)$ time. Duo uses $B=B^\star$ for these assignments. When a mover can switch carriers across two windows, Duo instead uses $B=B_{\rm mix}$, which allows partial SLM travel before charging for residual AOD motion.

\paragraph{Computing the bound.}
Sort movers by increasing distance. If the farthest mover uses the AOD, $D$ is fixed. For each attainable cap $K$, take positive savings $a-k_i\Delta_\epsilon$ among eligible SLM movers. At least one must attain $K$. If no mover at the cap has positive savings, include the one with the smallest penalty. If the farthest mover uses the SLM, $K$ is fixed. Sweep the last AOD mover, assigning later movers to the SLM and earlier ones to the cheaper carrier. Include the all-SLM case. Running sums make both sweeps linear after sorting.

With carrier switches, $H$ frames cover at most $H\delta$ per mover. Charge $a$ for each longer trip and at least $\min\{a,k_i\Delta_\epsilon\}$ for each remaining mover. Duo adds $nH\epsilon_{\rm stat}$ and $\lambda\max\{H\tau,A((d_{\max}-H\delta)_+)\}$, where $d_{\max}=\max_i d_i$ and $(x)_+=\max\{0,x\}$. Minimizing over $H\ge 1$ gives $B_{\rm mix}$.

\begin{algorithm}[!t]
\caption{Selecting a transport route for one stage}\label{alg:route}
\small
\begin{algorithmic}[1]
\REQUIRE Trap positions, targets, hardware parameters, radius $\rho$
\STATE Find a verified AOD route with loss $L_0$.
\STATE Set $B\leftarrow B_{\rm mix}$ if switches are allowed, else $B\leftarrow B^\star$.
\STATE \textbf{if} $B\ge L_0$ \textbf{then return} the AOD route.
\FOR{each candidate set of SLM moves}
  \STATE Plan SLM paths and return blocked moves to the AOD.
  \STATE Route AOD moves and score serial execution.
  \IF{overlap is enabled and both carriers are active}
    \STATE Check Eq.~\eqref{eq:clear} on the shared clock. Score feasible overlap using Eq.~\eqref{eq:clock}. On conflict, try shorter prefixes and prune conflicting supersets.
  \ENDIF
\ENDFOR
\STATE Test two-window splits when enabled.
\RETURN the best verified route, keeping the AOD route on ties.
\end{algorithmic}
\end{algorithm}

For example, consider one legal AOD wave with 99 moves of $150\um$ and one of $1\um$ on a 1,000-qubit register. At $\tau=2\us$, the cheapest relaxed assignment offloads only the short move. Its two refreshes cost more than the saved handoffs, even with perfect overlap. Since $B^\star=0.37584$ exceeds $L_0=0.37580$, Duo skips the search when each atom uses a single carrier.

Consider two assignments with the same AOD duration. Sending one extra mover to the SLM costs $k_i\Delta_\epsilon$ in moving loss. If it extends the frame count from $K$ to $K'$, it also costs $n(K'-K)\epsilon_{\rm stat}$, even when the AOD hides the entire extension. A short trip can therefore be profitable alongside another SLM trip yet cost more than a handoff pair when it triggers the first refresh.

\paragraph{Choosing which moves to offload.}
For stages that pass the screen, Duo generates candidate sets from distances, half-planes, conflict counts and a minimum-cost flow~\cite{cong,greene}. The flow graph links components in compatible tone order. Each component has a unit-capacity edge with cost equal to its negative weight. Sending up to $K_{\rm A}$ integral units of flow selects disjoint chains of maximum total weight under this order, one chain per AOD wave. Its complement supplies one candidate SLM set. Duo tries straight segments, L-shaped paths, dark lanes and four-leg corridors (Figure~\ref{fig:worked}d). It returns blocked moves to the AOD and scores the remaining routes both serially and, when clearance permits, concurrently.

\paragraph{Ruling out a better serial route.}
The screen above lets both carriers overlap perfectly. It cannot tell us whether overlap is essential. Simply serializing the route in Algorithm~\ref{alg:route} can overstate its value because a serial compiler could change the assignment or the handoff sites. To isolate the benefit of a shared clock, we fix the stage endpoints and give the serial compiler both freedoms.

\begin{duotheorem}[Serial transport at fixed endpoints]\label{thm:lbserial}
Fix the endpoints of a grounded-to-grounded stage and the loss model of Eqs.~\eqref{eq:loss}--\eqref{eq:frames}. Every legal serial schedule $s$ has transport loss $L(s)\ge\mathrm{LB}_{\rm vac\text{-}hyb}$. If a verified concurrent route has loss $U_{\rm conc}<\mathrm{LB}_{\rm vac\text{-}hyb}$, it beats every serial schedule for this stage, even with unrestricted handoffs.
\end{duotheorem}
\begin{proof}
Fix the total number $H$ of SLM frames, including those before or after a carrier switch. Serial execution adds carrier durations. Each frame incurs a base cost $c=n\epsilon_{\rm stat}+\lambda\tau$. Movers in $F=\{i:d_i>H\delta\}$ require the AOD. Each other mover needs a handoff pair or at least $k_i$ moving frames. These charges total at least
\[
 P_H = |F|a + \sum_{i\notin F}\min\{a,k_i\Delta_\epsilon\}.
\]
If $F$ is empty, the stage uses only the SLM or pays for at least two transfer rounds. Its loss is at least $Hc+\min\{\sum_i k_i\Delta_\epsilon, P_H+2\lambda t_{\rm tr}\}$.

Otherwise the farthest mover belongs to $F$. We charged it only for handoffs. If it moves for $f$ SLM frames, it still travels at least $d_{\max}-f\delta$ on the AOD. By subadditivity of the flight time in Eq.~\eqref{eq:aod}, the loss is at least
\[
 Hc + P_H + \lambda R t_{\rm tr} + \min_{0\le f\le H}\big\{f\Delta_\epsilon + \lambda t_{\AOD}(d_{\max}-f\delta)\big\}.
\]
Here $R$ lower-bounds the number of transfer rounds. The expression minimized over $f$ is a linear term plus the square root of a positive affine function, hence concave. It suffices to test $f=0$ and $f=H$. This reduces the inner search to two evaluations per frame count.

Start with $R=2$ transfer rounds. A shared pickup and drop require each pair in $F$ to share a tone or preserve order on each axis. Let $g_0,g_1$ be their signed gaps at the two stage endpoints on one axis. At pickup and drop, both gaps must be zero, both at least $d_s$, or both at most $-d_s$. The least total correction across these three choices is
\[
 \min\Big\{\sum_j |g_j|,\ \sum_j (d_s-g_j)_+,\ \sum_j (d_s+g_j)_+\Big\}.
\]
With only two rounds, all correction must come from SLM motion before pickup or after drop. Each mover can travel at most $H\delta$ across both intervals. If a pair needs more than $2H\delta$ on either axis, at least one extra round is unavoidable and we set $R=3$. The minimum of these bounds over integer $H$ from zero through $\lceil d_{\max}/\delta\rceil$ defines $\mathrm{LB}_{\rm vac\text{-}hyb}$. Beyond that point $F$ stays empty and only $Hc$ grows.
\end{proof}

\paragraph{Worked example.}
At $\tau=2\us$ and $\rho=0.75\um$, the three moves in Adder-100 stage~\#126 need $62$, $20$ and $20$ frames on the SLM alone. The serial bound reaches its minimum at $H=20$. Both short moves now fit on the SLM. The SLM can cover at most $20\delta=10\um$ of the longest trip ($30.516\um$). The AOD must supply at least $20.516\um$ of travel.

At this minimum, $Hc=0.00467$ and $P_H=0.00276$ nats. The two transfer rounds, residual flight and moving frames of the longest trip add $0.00814$ nats. The concurrent route costs $0.01505$, below Duo's serial route ($0.01772$) and the unrestricted serial bound ($0.01557$). Even the best serial route must lose at least $0.00051$ nats more than the concurrent route. When the concurrent loss reaches or exceeds the bound, the test is inconclusive.

\begin{table}[!t]
\caption{Unified-29. Time is the family-weighted geometric mean on default layouts. The last three columns report $\Fcz$ (\%) on default layouts, fixed NEAT traps and the same traps capped at ten tones per axis. Dashes indicate untested combinations.}
\label{tab:unified}
\footnotesize\centering
\setlength{\tabcolsep}{3.5pt}
\begin{tabular*}{\linewidth}{@{\extracolsep{\fill}}lrrrr@{}}
\toprule
Compiler & Time (ms) & Default & Fixed & $10{\times}10$\\\midrule
MQT Matching & 10.14 & 98.466 & \textemdash & \textemdash\\
NEAT & 72.78 & 98.815 & 98.815 & 98.815\\
Static Fast & 1.92 & 98.881 & 98.867 & 98.866\\
Static Balanced & 21.23 & 98.893 & 98.882 & 98.882\\
Static Quality & 74.59 & 98.903 & 98.894 & 98.893\\\midrule
Duo $10\us$ & 427.36 & 98.963 & 98.959 & \textemdash\\
Duo $2\us$ & 502.58 & 99.077 & 99.068 & 99.065\\
\bottomrule
\end{tabular*}
\end{table}

\paragraph{Choosing a mode under a compilation budget.}
The stage bound can rule out an offload, but searching every remaining stage takes time. Duo uses one Static Fast trace to predict whether to stop, try serial offload or run the full concurrent search. We fix the following rules on \PredCalRuns{} Unified-29 runs.

For a multi-wave stage, Duo estimates a distance budget $d_{\rm bud}=\min\{\delta(L_0-L_{1\text{-wave}}+a)/(n\epsilon_{\rm stat}+\Delta_\epsilon),\,1.35\,\delta T_{\AOD}/\tau\}$. It estimates the cost of retaining one, two or four AOD waves and moving the remaining short trips to the SLM. It also considers sets of moves on one side of the array. The estimate uses $|\Delta x|+|\Delta y|+4\um$ corridors, congestion parameters $\alpha_0=1.30$ and $C_{\rm corr}=48$, and an overlap cap $C_{\rm cap}=24$ movers. At $\tau\le 10\us$, Duo discounts predicted overlap by $p_{\rm clr}=e^{-\max(0,n_{\AOD}^{\rm eff}-18)/8}$ to account for congestion.

Duo keeps the static mode for predicted offload gains at or below $0.30$\,bp. Otherwise, it chooses serial execution unless overlap adds more than $0.80$\,bp. Sparse circuits with costly detours trigger the full search regardless of these thresholds ($\bar{M}\le 10$, $\tau\le 10\us$, detour share $>0.50$ and detour cost $>20$\,bp). The tighter policy sets both thresholds to zero. Predictions limit the search. Verified loss selects the route.

\paragraph{Retaining the best verified route.}
Balanced includes Fast's candidates, and Quality includes Balanced's. At fixed input, hardware, array and clearance rules, expanding the search cannot increase the best verified loss. Duo keeps the static trace unless a verified dynamic route lowers loss by more than $10^{-12}$ nats.

\section{Experimental Methodology}\label{sec:method}

\paragraph{Benchmarks and metrics.}
We fix five cohorts by SHA-256 digest. \textbf{Unified-29} combines nine mixed 1Q/CZ QASMBench programs~\cite{qasmbench} with five circuits each from NEAT's 3-regular Graphs, Random CZ matchings, ripple-carry Adder and QFT-like families (phases beyond $2^{-31}$ truncated). The \textbf{scaling suite} spans 44 circuits across the four families from 10 to 1,000 qubits, plus five seeds at 500 and 1,000 qubits. The \textbf{\QecCount{} single-round QEC circuits} cover rotated surface codes ($d=5$--$15$, up to 449 qubits) and bivariate bicycle codes (\texttt{bb72}--\texttt{bb288}, up to 576).

We test mode selection on two held-out sets. \textbf{A} (\PredATotRuns{} runs) covers exact QFT (64, 128, 256 qubits), 1,000-qubit $\mathrm{AQFT}_b$ ($b=8, 16, 24, 32$) and four multi-round QEC circuits (surface codes of distance 9 and 13, \texttt{bb144} and \texttt{bb288}). On four and five qubits at $b=2$ and full bandwidth, our QASM emitter matches the same-band reference to $1-|\mathrm{Tr}(U_{\rm ref}^\dagger U_{\rm emit})|/2^n\le\AqftUnitInfid$. This check excludes truncation error. \textbf{B} (\PredBWorkloads{} unseen circuits, \PredBTotRuns{} runs) adds staggered obstacles at $\rho=0.75\um$, $12{\times}12$ tone caps, MAJ/UMA adders ($258$ and $514$ qubits), Ising Trotter ($512$), 3-regular QAOA ($256$), fresh Graphs and Random instances ($500$ and $1{,}000$), repeated QEC and $512$-qubit $\mathrm{AQFT}_{12,24}$.

Each of the five Unified-29 families receives equal weight. Each circuit in family $f$ contributes $1/(5n_f)$ to the mean. We count a tie within $10^{-12}$ in $\Fcz$.

\begin{figure*}[!t]
\centering\includegraphics[width=\textwidth]{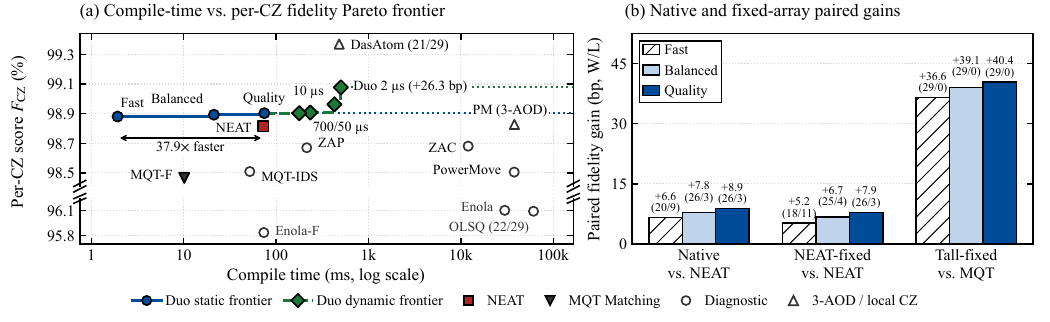}
\caption{Pareto frontiers and frozen-array controls. (a) Compile time vs.\ $\Fcz$ across 18 configurations on Unified-29; staircases mark Duo's verified static and dynamic frontiers. (b) Paired gains and W/L vs.\ NEAT (native, NEAT-frozen) and MQT Matching (tall).}
\Description{Compile-time versus per-CZ survival Pareto frontier across 18 compiler configurations alongside paired fidelity gains on three array policies.}
\label{fig:pareto}
\end{figure*}

\paragraph{Baselines and platform.}
We compare Duo-Static directly with NEAT~\cite{neat} and MQT Matching~\cite{mqt}. All three compile mixed 1Q/CZ circuits natively, complete all 29 inputs, match gate counts and pass single-AOD activation checks. NEAT synthesizes its array. MQT Matching uses a fixed tall array. We also run Duo on both reference arrays to separate the effect of trap layout from scheduling and routing. We verify the 1Q/CZ dependency graph and blockade constraints for every Duo trace.

We include nine diagnostic configurations in Figure~\ref{fig:pareto}a. ZAC~\cite{zac}, ZAP~\cite{zap} and MQT IDS~\cite{mqt} pass the activation check on only a subset. We use CZ-only adapters for PowerMove~\cite{powermove} and Enola~\cite{enola}. The three-AOD PowerMove result lacks a geometry check. Two other CZ-only adapters, OLSQ-DPQA~\cite{olsq} and DasAtom~\cite{dasatom}, report scores on only \OlsCount{} and \DasCount{} completed inputs, respectively.

We run each compiler on a single Apple M4 core. We build the C++20 code with Clang (\texttt{-O3} and \texttt{-march=native}). Table~\ref{tab:unified} times Duo's C++ interface, NEAT's native solver and MQT's compile call. We report end-to-end time separately. Across five trials, the median Fast solve time is \RepUniFastMs{}\,ms (IQR \RepUniFastIqr{}\,ms), versus \RepUniNeatMs{}\,ms for NEAT. The 120\,s cutoff affects \DasCutoffs{} DasAtom runs.

\section{Evaluation and Co-Design Analysis}\label{sec:eval}

\subsection{Single-AOD frontier, frozen arrays, and tone caps}
On default layouts, Static Fast takes \FastTime{}\,ms against 72.78\,ms for NEAT, a $\FastSpeed\times$ speedup at the compiler interface and $\TraceSpeed\times$ end to end (Table~\ref{tab:unified}). Fast improves $\Fcz$ by \FastDelta{}\,bp, winning on \FastWins{} inputs and losing on \FastLosses{}. Excluding Graphs leaves \LeaveGraphs{}\,bp. At a compile time close to NEAT's, Static Quality gains \QualityDelta{}\,bp and wins on \QualityWins{} inputs.

Holding NEAT's traps fixed leaves \NeatQualDelta{}\,bp for Quality (Figure~\ref{fig:pareto}b). Quality can still use up to 16 column tones, compared with 10 for NEAT. Capping both axes at ten retains \NeatTenQualRetainPct{} of the fixed-array gain (\NeatTenQualBp{}\,bp, \NeatTenQualWins{} wins). Median solve times on these traps are 48.66\,ms for capped Quality and 46.55\,ms for NEAT. On the tall array, Quality gains \TallQualDelta{}\,bp over MQT Matching across all 29 circuits. Against ZAC, the gain is \ZacDelta{}\,bp on its \ZacPairs{} valid inputs.

\subsection{Dual-carrier co-design and overlap tolerances}\label{sec:eval_dual}
At $\tau=700\us$, Duo retained the Static Quality trace on all \SlowIdent{} circuits with either activation or swept-safe checks. The best static loss stayed constant or fell as the search expanded from Fast to Balanced to Quality in \NestedCount{} of \NestedTotal{} circuit--array pairs.

\begin{figure*}[!t]
\centering\includegraphics[width=\textwidth]{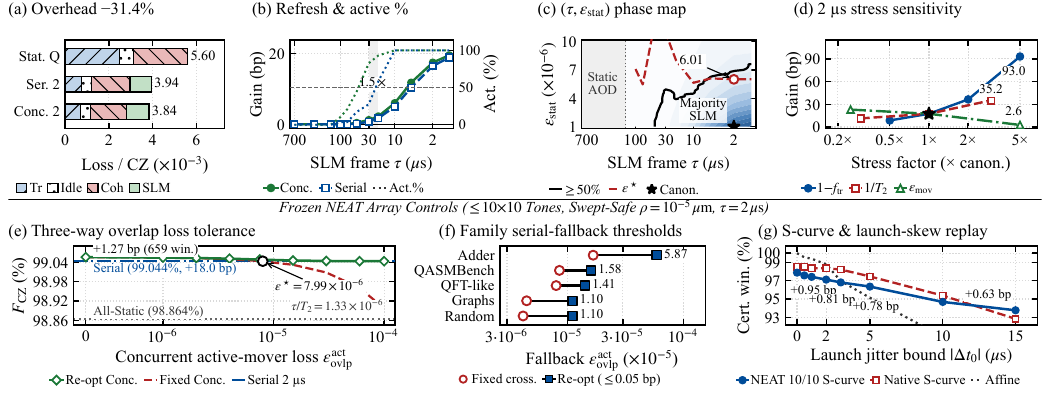}
\caption{Dual-carrier co-design. (a) Overhead/CZ across static, serial, and concurrent $2\us$. (b) Gain and active \% over $\tau\in[1,700]\us$ (\SeqThreshold{}$\to$\ConcThreshold{}\,µs majority). (c) $(\tau,\epsilon_{\rm stat})$ map ($\epsilon_{\rm stat}^{\star}=\StatBreak$). (d) $2\us$ sensitivity. (e--g) Frozen NEAT ($\le 10{\times}10$ tones, $\rho=10^{-5}\um$, $2\us$): (e) $\Fcz$ vs.\ $\epsilon_{\rm ovlp}^{\rm act}$ ($\epsilon^\star=\TwNeatActStar$; $\tau/T_2=\TwRegCeil$), (f) family fallback ($\le 0.05$\,bp), (g) skew replay.}
\Description{Seven-panel hardware co-design figure showing loss decomposition, refresh-time sweep, 2D stationary-loss phase map, parameter sensitivity, three-way overlap loss tolerance, family fallback thresholds, and launch-skew trajectory replay.}
\label{fig:codesign}
\end{figure*}

At the projected $2\us$ operating point, Duo reaches \TwoScore{}, a gain of 17.42\,bp over Static Quality on Unified-29. Handoff loss falls by \TransCut{}, decoherence loss by \CohCut{} and controllable overhead by \OverheadCut{} (Figure~\ref{fig:codesign}a). Serial offload alone contributes 16.44\,bp. Overlap adds 0.97\,bp and changes which circuits can use the SLM profitably. The slowest tested refresh that improves the suite score and activates the SLM on a majority of circuits shifts from \SeqThreshold{}\,$\mu$s to \ConcThreshold{}\,$\mu$s (Figure~\ref{fig:codesign}b).

Holding the $2\us$ routes fixed, Duo saves $\StatGain$ nats per CZ while exposing stationary atoms to $\StatFrames$ atom-frames per CZ. Dividing the saving by the exposure gives the extra stationary loss that would erase the gain. Adding this to the nominal loss gives $\epsilon_{\rm stat}^\star=\StatBreak$ (Figure~\ref{fig:codesign}c). Even at five times the nominal moving loss, Duo retains 2.63\,bp (Figure~\ref{fig:codesign}d).

\paragraph{Loss and timing margins.}
Figure~\ref{fig:codesign}e--g varies the cost of simultaneous motion on NEAT's frozen traps ($\le 10{\times}10$ tones, $\rho=10^{-5}\um$). Static scores \TwNeatStatic{}. Serial reoptimization adds \TwNeatSerBp{}\,bp (\TwNeatSerial{}). Concurrent routing reaches \TwNeatConc{}, a further \TwNeatOvlpBp{}\,bp across \JitNeatWins{} windows (\TwNeatRegFrames{} register and \TwNeatActFrames{} active overlap frames/CZ).

The shared clock sets a limit on tolerable excess loss. For the same paths, hiding $\Delta t_{\rm ovlp}$ saves $n\Delta t_{\rm ovlp}/T_2$ nats. If simultaneous motion costs an extra $\epsilon_{\rm ovlp}^{\rm reg}$ per register atom per frame, the net saving is
\[
 n\Delta t_{\rm ovlp}\!\left(\frac{1}{T_2}-\frac{\epsilon_{\rm ovlp}^{\rm reg}}{\tau}\right).
\]
Both terms grow with register size. Thus a larger register can increase the benefit of hiding time without raising the tolerable loss per atom-frame, $\tau/T_2=\TwRegCeil$. Against a reoptimized serial competitor, the fixed concurrent routes break even earlier at $\TwNeatRegStar$ ($\TwNatRegStar$ on native arrays). Reoptimization retires all \JitNeatWins{} concurrent windows by the analytical ceiling. For local loss, let $m$ count atoms moving on the SLM or held by the AOD, averaged over the overlap. Only those atoms pay the penalty, while all $n$ benefit from a shorter clock. Replacing $n$ by $m$ in the penalty term raises the break-even loss per active atom-frame to $(n/m)\tau/T_2$ for the same paths.

With this local penalty, fixed routes break even against serial at $\TwNeatActStar$ nats per active atom-frame on NEAT's traps and $\TwNatActStar$ on native arrays. Reoptimization can serialize individual stages as loss increases. The remaining overlap gain falls to $0.05$\,bp at $\TwFamReoptGraphs$ for Graphs and Random but only at $\TwFamReoptAdder$ for Adder (Figure~\ref{fig:codesign}f).

Launch skew can also invalidate a spatially legal schedule. We replay minimum-jerk AOD motion against the SLM's staircase of $2\us$ frames (Figure~\ref{fig:codesign}g). Sampling every $0.25\us$ accepts \JitNeatTwoPct{} of windows under $\pm2\us$ skew. Checking the entire path within each sampling interval confirms \ContNeatTwoPct{}, down from \ContNeatZeroPct{} at zero skew. Serializing unverified windows leaves a gain of \ContNeatTwoBp{}\,bp over serial at $\pm2\us$.

\begin{table}[!t]
\caption{In-plane clearance $\rho$ ($\mu$m) on native arrays. Pass counts all tested routes. Static gives $\Fcz$ (\%) for Quality on Unified-29 and Fast at 1,000 qubits. The last columns give successive gains in bp from serial offload and overlap at $2\us$.}
\label{tab:swept}
\footnotesize\centering
\setlength{\tabcolsep}{3.5pt}
\begin{tabular*}{\linewidth}{@{\extracolsep{\fill}}lcrrrr@{}}
\toprule
Suite & $\rho$ & Pass & Static & +Serial & +Overlap\\\midrule
Unified-29 & $10^{-5}$ & 232/232 & 98.880 & +17.71 & +1.38\\
Unified-29 & 0.25 & 87/87 & 98.858 & +18.93 & +1.46\\
Unified-29 & 0.50 & 87/87 & 98.836 & +20.26 & +1.45\\
Unified-29 & 0.75 & 87/87 & 98.816 & +21.19 & +1.46\\\midrule
1,000q & $10^{-5}$ & 12/12 & 93.21 & +21.6 & +16.2\\
1,000q & 0.75 & 12/12 & 90.18 & +34.3 & +26.5\\
\bottomrule
\end{tabular*}
\end{table}

\subsection{In-plane swept-safe routing across clearances}\label{sec:eval_swept}
Only \SweptPass{} of \SweptTotal{} native traces planned with pickup checks also clear the full path at $\rho=10^{-5}\um$. Replanning with swept checks makes all 203 pass. Including the serial controls gives \SweptNatAllPass{} passes (Table~\ref{tab:swept}). On fixed NEAT and tall arrays, all 87 runs per array pass at the same radius. Across arrays, sizes and radii, all \SweptAllTotal{} swept-safe runs meet their respective targets.

Wider clearance forces more AOD detours. At $\rho=0.75\um$ on Unified-29, Static Quality loses 8.71\,bp relative to activation-only routing, while Duo at $2\us$ loses 3.48\,bp. Serial offload accounts for \SweptMaxSerShare{} of the gain over the swept static route. At 1,000 qubits, overlap supplies \SweptScaleOvlpShare{} of the gain over swept Static Fast. These suites differ in both circuit mix and compiler settings. Section~\ref{sec:eval_laws} isolates the effect of register size.

\begin{figure*}[!t]
\centering\includegraphics[width=\textwidth]{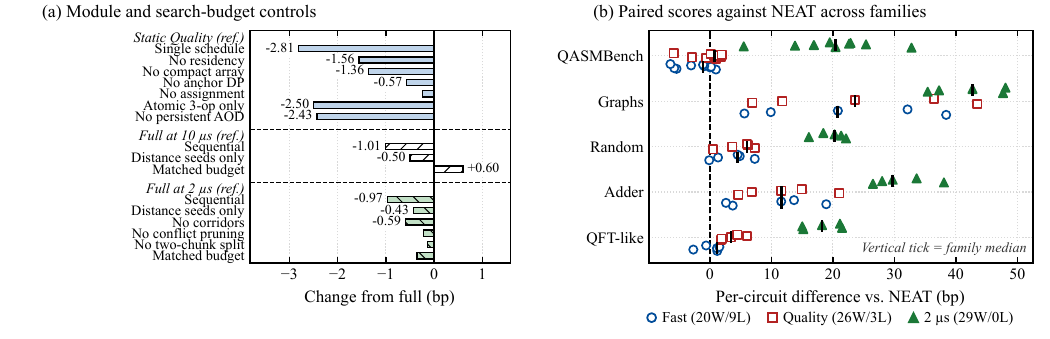}
\caption{Algorithmic ablations and per-circuit score distributions. (a) Fidelity impact of disabling individual static and dynamic modules relative to each block's full configuration. (b) Paired $\Fcz$ differences against NEAT across all 29 circuits.}
\Description{Horizontal bar chart of 19 module ablations and per-circuit score differences against NEAT across five circuit families.}
\label{fig:ablation}
\end{figure*}

\begin{figure*}[!t]
\centering\includegraphics[width=\textwidth]{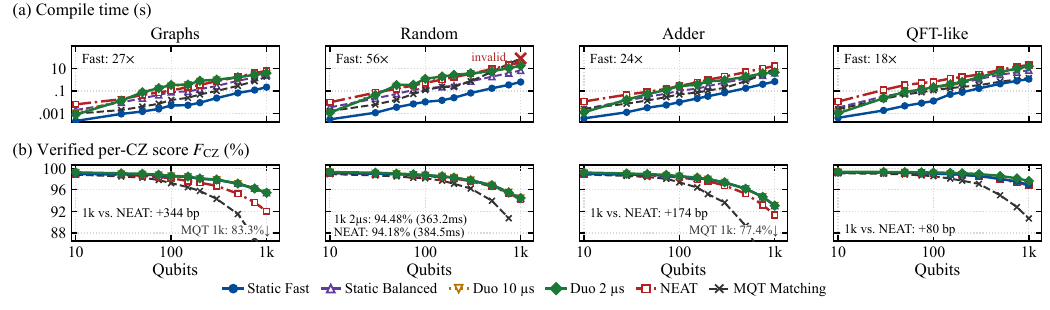}
\caption{Scaling from 10 to 1,000q across four families (log-log compile time and verified $\Fcz$; cross: MQT's invalid Random-1000 trace), annotated with 1,000q speedups, $\Fcz$ gains, and execution times.}
\Description{Compile-time and per-CZ survival scaling curves from 10 to 1,000 qubits across Graphs, Random, Adder, and QFT-like benchmarks.}
\label{fig:scale}
\end{figure*}

\subsection{Module ablations and circuit-level survival}
Figure~\ref{fig:ablation}a separates the effects of scheduling and transport. Restricting Duo to one scheduler costs 2.81\,bp. Forcing every AOD wave to pick up, move and drop all its atoms costs 2.50\,bp. Disabling zone residency costs 1.56\,bp. These interventions interact because reusing a trap removes a move from the router's input.

There are two ways to measure overlap. Serializing the same paths at $2\us$ costs 1.33\,bp. Letting the compiler choose new serial paths narrows the gap to 0.97\,bp. At $10\us$ the corresponding penalties are 3.19 and 1.01\,bp. We use the reoptimized serial route when attributing gains to concurrent execution.

Across circuits (Figure~\ref{fig:ablation}b), $2\us$ Duo beats NEAT on all 29 inputs, cutting 100q waves \RandomStaticWaves{}$\to$\RandomDualWaves{} (Random) and \QftStaticWaves{}$\to$\QftDualWaves{} (QFT-like) and multiplying $\Ftot$ by $\GraphsRatio\times$--$\QftRatio\times$ ($\QftStaticSurvival\to\QftDynamicSurvival$ on QFT-100).

\subsection{Scaling to 1,000 qubits, QEC, and control streams}
All 176 Duo and 44 NEAT runs pass verification across the 44-circuit suite. MQT Matching passes \ValidMqt{}/44, failing on \texttt{random\_n1000}. At 1,000 qubits, Static Fast, Balanced and $2\us$ Fast improve both $\Fcz$ and compile time over NEAT in all four families (Figure~\ref{fig:scale}). Static Fast takes \MinStaticMs{}--\MaxStaticExactMs{}\,ms, a 18--56$\times$ speedup.

\paragraph{Routing at fixed placement.}
We freeze Static Fast placements at 1,000 qubits and vary only the router. With clique search and micro-shifts disabled, enabling PAV raises the geometric mean $\Fcz$ over the four families from 93.35\% to 94.91\% (156.7\,bp). Geometric mean compile time rises from 0.29 to 0.53\,s. Adding both refinements yields 94.97\% in 0.57\,s. Most of the gain in this sequence comes from moving blocked atoms toward their targets while preserving room for neighboring tones.

At a fixed register size, the number of movers per stage helps explain the varying returns from offload. Graphs packs about \ScaleGraphsMeanMovers{} movers into each of four wide stages. Neither Graphs nor Adder selects SLM frames. Random gains \ScaleRandomDynOwnBp{}\,bp over Static Fast. In QFT-like stages, only \ScaleQftMeanSlmMovers{} SLM movers are active per frame. Offloading these moves cuts AOD waves from 11,600 to 3,534 and gains \ScaleQftDynOwnBp{}\,bp.

The controller must deliver \QftFrames{} frames for QFT-1000. Trajectory descriptors reduce the stream from \QftGiB{}\,GiB of bitmaps to \StreamVecMiB{}\,MiB (\StreamVecZlibKiB{}\,KiB compressed). This reduces storage and transfer demand. The controller must still sustain the projected $2\us$ playback interval.

The best of Static Fast, Balanced and $2\us$ Fast beats NEAT on \QecWins{}/\QecCount{} QEC circuits. The $2\us$ Fast mode alone wins 19/20 multi-seed comparisons at 500 and 1,000 qubits. Replaying Unified-29 under five AOD velocity laws gives \KinMinBp{}--\KinMaxBp{}\,bp over static at $2\us$.

\begin{figure*}[!t]
\centering\includegraphics[width=\textwidth]{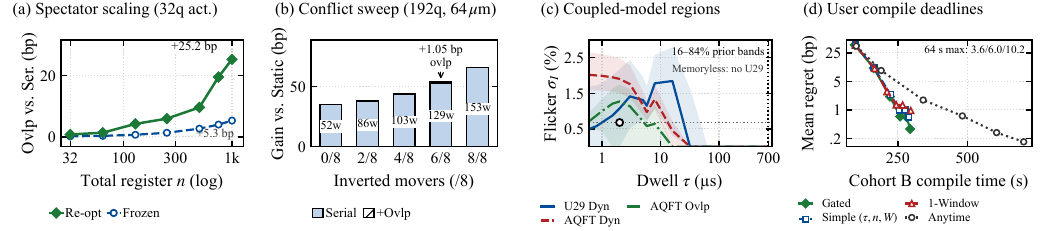}
\caption{(a) Active 32q QFT in \SpecMinQubits{}--\SpecMaxQubits{}q registers. (b) Conflict sweep ($+\ConfMeanShiftUm\um$, $\le10{\times}10$ tones, \ConfQubits{}q). (c) Cumulative-history regions for Unified-29 dynamic and orthogonal-channel AQFT dynamic/overlap: total gain $>\CoupledDynThreshold$\,bp and overlap $>\CoupledOvlpThreshold$\,bp; shades span prior-ensemble percentiles, not measurement errors. The open marker is the \CoupledSigmaScenario{}\% temporal-noise scenario; the vertical line is LCoS dwell. (d) Pre-specified deadlines $D\in\{\UserRunDeadlines\}$\,s/run on B; x is realized cohort time.}
\Description{Spectator and conflict sweeps, assumption-conditioned temporal-noise boundaries with ensemble bands, and four mode-selection policies under pre-specified user deadlines.}
\label{fig:laws}
\end{figure*}

\begin{table}[!t]
\caption{Loss at fixed endpoints ($10^{-3}$ nats). The skew margin is the unrestricted serial lower bound minus the worst concurrent loss within $\pm2\us$ of launch skew. Column two assumes zero skew.}
\label{tab:certs}
\footnotesize\centering
\setlength{\tabcolsep}{4pt}
\begin{tabular*}{\linewidth}{@{\extracolsep{\fill}}lrrr@{}}
\toprule
Stage & Concurrent & Serial bound & Skew margin\\\midrule
Adder-100 \#126 & 15.053 & 15.566 & 0.379\\
Adder-100 \#110 & 13.242 & 14.272 & 0.897\\
QFT-50 \#133 & 12.612 & 13.572 & 0.893\\
QFT-75 \#206 & 15.088 & 15.218 & 0.031\\
QFT-50 \#136 & 11.893 & 12.064 & 0.104\\
QFT-50 \#130 & 13.390 & 13.519 & 0.062\\
QFT-50 \#128 & 14.299 & 14.399 & 0.033\\
\bottomrule
\end{tabular*}
\end{table}

\begin{table}[!t]
\caption{Mode selection. Mean and maximum regret are in bp relative to the best of the three modes. Time is total compilation time (s). Local anytime, Batch and Gated use equal total time in each set. Batch shows the shuffle ranked 500th of 1,000 by mean regret.}
\label{tab:modeselect}
\footnotesize\centering
\setlength{\tabcolsep}{2.6pt}
\begin{tabular*}{\linewidth}{@{\extracolsep{\fill}}lrrrrrr@{}}
\toprule
 & \multicolumn{3}{c}{Held-out A (76 runs)} & \multicolumn{3}{c}{Unseen B (64 runs)}\\
\cmidrule(lr){2-4}\cmidrule(l){5-7}
Policy & Mean & Max & Time & Mean & Max & Time\\\midrule
Full Duo & 0.00 & 0.00 & 787.4 & 0.00 & 0.00 & 418.0\\
One window & 1.08 & 24.19 & 646.3 & 0.97 & 10.23 & 281.4\\
Wave count & 0.64 & 7.61 & 713.5 & 0.68 & 5.97 & 289.2\\\midrule
Local anytime & 2.29 & 26.36 & 696.8 & 2.28 & 12.08 & 294.3\\
Batch & 1.08 & 24.19 & 696.8 & 1.27 & 19.39 & 294.3\\
\textbf{Gated} & 0.24 & 3.42 & 696.8 & 0.34 & 3.60 & 294.3\\\midrule
Gated (tight) & 0.16 & 3.42 & 720.5 & 0.20 & 2.57 & 315.7\\
\bottomrule
\end{tabular*}
\end{table}

\subsection{When does concurrent transport pay off?}\label{sec:eval_laws}
\paragraph{Coupled model.}
We check clearance again when timing changes and use a verified AOD route if the check fails. At $2\us$ and \CoupledSigmaScenario{}\% temporal RMS, Unified-29's cumulative-history model gives \CoupledDynMedian{}\,bp median total gain (16th--84th: \CoupledDynLow{}--\CoupledDynHigh{}) and \CoupledOverlapMedian{}\,bp median overlap gain. Its median total-gain ceiling is \CoupledDynCeiling{}\%. The equally anchored memoryless model has no positive Unified-29 region. Orthogonal AQFT remains positive under both histories (cumulative total/overlap \CoupledAqftDynMedian{}/\CoupledAqftOvlpMedian{}\,bp). LCoS yields no positive region in either model. The separate conservative bound certifies some draws on \CoupledNewCert{} witnesses; the remaining comparisons are inconclusive. Original fixed-loss certificates remain unchanged.

\paragraph{Spectator scaling vs.\ conflict multiplicity.}
We keep a 32-qubit QFT active and increase the register from \SpecMinQubits{} to \SpecMaxQubits{} qubits (Figure~\ref{fig:laws}a). With routes fixed, the gain from overlap rises from \SpecFixLowOvlpBp{} to \SpecFixHighOvlpBp{}\,bp. Reoptimizing both routes raises it from \SpecReoptLowOvlpBp{} to \SpecReoptHighOvlpBp{}\,bp. Spectators benefit from a shorter clock even when they never move.

We then vary order inversions while holding geometry and mean displacement fixed (Figure~\ref{fig:laws}b). With no inversions, one AOD wave suffices. At eight inversions, the SLM carries every move. Neither endpoint leaves work for both carriers. Overlap peaks at six inversions (\ConfPeakOvlpBp{}\,bp), where the AOD still has enough work to hide an SLM transfer.

\paragraph{Isolating the benefit of overlap.}
At $\rho=0.75\um$ and $\tau=2\us$, \LbUniTotStages{} Unified-29 stages move atoms. In \LbUniSuffStages{} of them, the carriers do not overlap or a serial route with matching endpoints costs at most $10^{-6}$ nats more. Of the remaining \LbUniActiveStages{} stages, \LbUniPureCert{} beat every serial schedule at fixed endpoints under the fixed-loss model (Theorem~\ref{thm:lbserial}, Table~\ref{tab:certs}). Even with unrestricted handoffs and $\pm2\us$ launch skew, all \CertSkewPass{} margins stay positive. Allowing $10^{-5}\um$ tone tolerance leaves the bounds unchanged. Four cases lack a matching serial trace from Duo. The bound still applies because it uses only endpoints and device parameters. The other \LbUniOpenStages{} stages remain inconclusive.

The smallest margin occurs in QFT-75 stage~\#206. At zero skew the concurrent route costs $15.088\times 10^{-3}$ nats against a serial lower bound of $15.218\times 10^{-3}$. Charging the extra time for launch skew leaves only $0.031\times 10^{-3}$ nats. Additional loss confined to the concurrent route could exhaust this margin, leaving the comparison open. A circuit can still gain from overlap on stages where the bound is inconclusive.

\paragraph{Circuit-level gains.}
Gains span \CleanQftSixtyFourTotBp{}--\CleanQftTwoFiveSixTotBp{}\,bp on exact 64--256q QFT and reach \CleanAqftEightTotBp{}, \CleanAqftSixteenTotBp{}, \CleanAqftTwentyFourTotBp{}, and \CleanAqftThirtyTwoTotBp{}\,bp on 1,000q $\mathrm{AQFT}_b$ at $b=8,16,24,32$ (\CleanAqftThirtyTwoShare{} overlap at $b=32$).

\paragraph{Selecting a mode under a time budget.}
Table~\ref{tab:modeselect} separates search quality from the time available for compilation. All tested refresh times fall below Full Duo's $250\us$ cutoff. One-window search uses a $100\us$ cutoff. We fit the search order and wave-count predictor on \FrontCalibrationCount{} Unified-29 settings, holding out entire circuits. The predictor uses the frame time, register size and total and per-stage static wave counts. Each configuration shares one static route across four settings.

Given the same local budget as gating, anytime search tries distance seeds, one window and then full search, keeping the best completed route. On B, both spend \PredBConfSec{}\,s. Gating cuts mean regret from \PairBLocalMean{} to \PredBConfMeanBp{}\,bp and worst regret from 12.08 to 3.60\,bp. Its largest gains occur on repeated QEC and carry shuttles. Tight gating increases coverage within $0.5$\,bp from 49 to \FrontBTightWithin{} of \PredBTotRuns{} runs at a cost of \FrontBTightSeconds{}\,s.

Figure~\ref{fig:laws}d fixes deadlines before each run. Starting from Static Fast, gating leads both predictors on B from \UserLeadDeadline{}\,s per run. At \UserMaxDeadline{}\,s, its worst regret is \UserGatedMax{}\,bp. Anytime search reaches \UserAnytimeMean{}\,bp mean regret but consumes \UserAnytimeTime{}\,s in total against \UserGatedTime{}\,s for gating. With the latter budget shared across B, median batch regret over 1,000 shuffles is \PairBShuffleMed{}\,bp (P5--P95 \PairBShuffleLow{}--\PairBShuffleHigh{}).

\paragraph{Sensitivity to routing and control costs.}
With the array held fixed, fallback routing gains $(\ParentAdderBp,\ParentSmallBp,\ParentLargeBp)$\,bp over serial on Adder-100, QFT-50 and QFT-75. On orthogonal channels we jointly choose bends, serialize inconclusive windows, and compare each stage with verified all-AOD routing through its exact endpoints. With $1\us$ half-price turns, serial/overlap gains on $\mathrm{AQFT}_{32}$ are \ChannelTwoSerialBp{}/\ChannelTwoOvlpBp{}\,bp at $2\us$ and \ChannelFiveSerialBp{}/\ChannelFiveOvlpBp{} at $5\us$ (\ChannelTwoTotalNats{}/\ChannelFiveTotalNats{} nats total). Relative to native Static Fast the totals are \ChannelTwoNativeBp{}/\ChannelFiveNativeBp{}\,bp. Layer entry/exit leaves \ChannelLayerTotalBp{}\,bp at $2\us$. On a common layer, active loss $5\times 10^{-5}$ leaves \ChannelNoiseOvlpBp{}\,bp of overlap.

\section{Co-Design Guidelines and Related Work}\label{sec:related}

\paragraph{Refresh and register size.}
At slow refresh rates, the register-wide cost dominates. Duo retains static routing in the held-out $200\us$ runs and uses \ChannelSlowFrames{} SLM frames at the $696\us$ LCoS setting. At $2\us$ per frame, serial offload captures most of the gain on Unified-29. In the cumulative-history model, overlap adds just \CoupledOverlapMedian{} of \CoupledDynMedian{}\,bp. Large registers with narrow stages provide a stronger case for synchronized control. On 1,000-qubit $\mathrm{AQFT}_{32}$ with orthogonal channels and half-price $1\us$ turns, serial offload gains \ChannelTwoSerialBp{}\,bp and overlap adds \ChannelTwoOvlpBp{}\,bp under fixed loss. With cumulative heating, the corresponding median total and overlap gains are \CoupledAqftDynMedian{} and \CoupledAqftOvlpMedian{}\,bp.

\paragraph{Implications for controller design.}
For a workload with many crossing moves, the first question is how many AOD waves disappear when the SLM takes the blocked atoms. That benefit is available on a controller that runs the carriers in sequence. A shared launch clock pays off only for the remaining intervals in which both carriers have useful work and can maintain clearance. In particular, an all-SLM assignment can eliminate many transfers while offering no opportunity for overlap.

A hardware evaluation should therefore measure excess loss during simultaneous motion on both active atoms and stationary spectators. A register-wide penalty can erase the advantage of overlap even on a narrow stage. With a local penalty, a small active set can protect the rest of the register from idle time at little additional cost.

\paragraph{Zoned placement and reuse.}
ZAC avoids return trips by reusing atoms in the entanglement zone~\cite{zac}. EZCache uses selective illumination to park idle atoms in a dark part of that zone~\cite{ezcache2026}. Under Duo's global beam, an idle atom at a lit site incurs loss at every pulse. Duo keeps it there when the estimated cost of leaving and returning justifies the exposure.

\paragraph{Progress within one AOD}
Mantra changes gate schedules to reduce movement~\cite{mantra2025}. ZAP couples look-ahead placement with conflict-aware routing~\cite{zap}. Routing-aware placement anticipates serialization~\cite{routingaware2025}, and relaxed routing interleaves shifts with pickups and drops~\cite{mqt}. When conflicts persist, NEAT chooses waypoints for blocked atoms in turn and carries unfinished moves across waves~\cite{neat}. Duo optimizes those waypoints jointly on each axis. For fixed finishers, it minimizes weighted squared residual distance subject to tone spacing.

\paragraph{Alternatives to serial transport.}
Atomique and PowerMove can spread moves across multiple AOD arrays~\cite{powermove,atomique}. Piqasso uses vertical detours to bypass planar conflicts~\cite{piqasso2026}. BRIDGE-H adds data motion to a dual-species relay plan when it improves modeled fidelity~\cite{bridge}. With one crossed AOD, Duo weighs saved handoffs and hidden time against register-wide SLM refresh loss. Its lower bound can rule out unprofitable offloads before pathfinding.

\paragraph{Moving occupied SLM traps.}
OLSQ-DPQA models transfers to and from stationary SLM traps~\cite{olsq}. In NAQsim's D3-ROT, the controller switches off SLM illumination while AODs rotate a patch~\cite{naqsim2026}. Duo moves occupied SLM traps between gates and checks their paths against the AOD grid on a shared clock. Experiments demonstrate coherent rearrangement in circuits~\cite{evered2026} and parallel holographic transport~\cite{engel,hoare,slmassembly}. Duan et al.\ measure axial qubit coherence with $1.044\,\mathrm{ms}$ SLM frames~\cite{duan2026}. Phase-stable synthesis~\cite{wpgs} and fast optical switching~\cite{ripa} address distinct control requirements. The $2\us$ dual-carrier setting remains a projection.

\paragraph{Comparing concurrent and serial transport.}
Khusainov et al.\ compare compilers via a common representation~\cite{khusainov2026}. NAKO provides executable schedules with attainable resource counts~\cite{nako}. Constantinides et al.\ bound the number of routing steps for permutations~\cite{constantinides2024}. Duo bounds the loss of every serial schedule for given stage endpoints. A verified concurrent route below that bound certifies a strict advantage under the fixed-loss model.

\section{Conclusion}\label{sec:conclusion}

At a projected $2\us$ per frame, serial offload captures 94.4\% of Duo's gain on Unified-29. Overlap matters more when a few moves hold up a large register. In \CertSkewPass{} stages, even an optimal serial scheduler cannot match the concurrent route at fixed endpoints under the fixed-loss model. A single static compilation helps Duo choose which mode to explore, reducing mean regret on unseen workloads from \PairBLocalMean{} to \PredBConfMeanBp{}\,bp at equal compilation time.

\ifdefined\DuoAnonymous\else
\begin{acks}
This work was supported by the National Key Research and Development Program of China under Grant 2025YFE0217200, the National Natural Science Foundation of China (Grant No.~92365111), and the Beijing Natural Science Foundation (Grant No.~Z220002).
\end{acks}
\fi

\clearpage
\balance
\begingroup
\emergencystretch=1.5em
\bibliographystyle{ACM-Reference-Format}
\bibliography{references}
\endgroup

\end{document}